\documentclass[11pt]{article}%
\usepackage{amssymb}
\usepackage{amsfonts}
\usepackage{amsmath}
\usepackage{graphicx}%
\usepackage{url}
\usepackage[hidelinks]{hyperref}
\usepackage{float}
\usepackage{xcolor,soul}
\providecommand{\U}[1]{\protect\rule{.1in}{.1in}}
\usepackage[caption=false]{subfig}
\usepackage{xifthen}

\newcommand{\Tinf}{T_\mathrm{inf}}
\newcommand{\Tcure}{T_\mathrm{cure}}

\usepackage{xifthen}

\newcommand{\ascP}[1]{{\mathopen{}\left(#1\right)\mathclose{}}}
\newcommand{\ascB}[1]{{\mathopen{}\left[#1\right]\mathclose{}}}

\newcommand{\niceurl}[1]{\textcolor{blue}{\href{#1}{\url{#1}}}}

\newcommand{\EV}[2][]{\mathbb{E}\ifthenelse{\isempty{#1}}{}{^{#1}}\ascB{#2}}

\newcommand{\Var}[2][]{\mathrm{Var}\ifthenelse{\isempty{#1}}{}{^{#1}}\ascB{#2}}

\newcommand{\Prb}[1]{\Pr\ascB{#1}}

\newcommand{\expf}[1]{\exp\ascP{#1}}

\newcommand{\Gammaf}[2][]{\Gamma\ifthenelse{\isempty{#1}}{}{^{#1}}\ascP{#2}}

\newcommand{\logf}[2][]{\log\ifthenelse{\isempty{#1}}{}{_{#1}}\ascP{#2}}

\renewcommand{\d}{\mathrm{d}}

\newcommand{\e}{\mathrm{e}}

\newcommand{\transpose}{\intercal}

\def\CWD{.}

\begin{document}

\title{Unraveling the fractional SIS epidemic process}
\author{Brian L. Chang, Matteo D'Alessandro and Piet Van Mieghem\thanks{Faculty of
Electrical Engineering, Mathematics and Computer Science, Delft University of
Technology, P.O. Box 5031, 2600 GA Delft, The Netherlands; email:
B.L.Chang@tudelft.nl}}
\date{Delft University of Technology \\
11 December 2026}
\maketitle

\begin{abstract}
Fractional calculus allows us to extend any continuous-time Markov process to a broader class in the fractional order $\alpha$, with a highly attractive exact solution, where the exponential eigenfunctions are replaced by Mittag-Leffler eigenfunctions. The mathematical elegance raises the question of the physical meaning of the $\alpha$-fractional extension. While confining to simple SIS epidemics on small graphs, we unravel here some of its underlying mechanisms. Although a complete and precise understanding is not yet achieved, our results on time-varying epidemic rates (that occur in real epidemics over its entire course) seem to point towards a physically correct interpretation of the $\alpha$-fractional extension of Markov processes.
\end{abstract}

\section{Introduction}\label{ch:frac:intro}
For many interacting systems, the physical law is difficult to describe, although in several cases of interest, the precise governing equation can be expressed exactly. In the particular case of an epidemic on any network with $N$ nodes and with an arbitrary compartmental structure \cite{RBC5}, the governing equations in a Markovian setting are exactly described \cite{J82,PA2} by a set of \textit{linear} differential equations in the probability state vector. Unfortunately, the dimension of that state vector consists of all combinations of possible infection states in the ensemble of $N$ nodes, leading for $k$ compartments, to $k^{N}$ states. Although the physics can be mathematically described exactly, an exponentially large system of linear equations cannot be solved for large $N$. Naturally, the powerful, first-order mean-field approximation, which replaces the random variable of each nodal state by its expectation (explained in \cite{PA2,J52,J69}), reduces the $2^{N}$ linear equations for $k=2$ compartments as in susceptible-infected-susceptible (SIS) epidemics, to which we limit ourselves in the sequel, to $N$ non-linear equations, which can be solved efficiently numerically. More generally, the class of ``Local rule, Global emergence'' (LrGe) processes on a network is defined by a general mean-field equation (see \cite{J178} and reference therein)
\begin{equation}\label{eq:frac:LrGe}
	\frac{\d x_{i}(t)}{\d t} = f_{i}\ascP{x_{i}(t)}
	+ \sum_{j=1}^{N} a_{ji} \, g\ascP{x_{i}(t),x_{j}(t)}
\end{equation}
where the \textit{nodal state} of node~$i$ at time~$t$ is denoted by $x_{i}(t)$ and the nodal state vector by $x(t)=(x_{1}(t),\ldots,x_{N}(t))^{\transpose}$. The function~$f_{i}(x_{i}(t))$ describes the \textit{self-dynamics} of node~$i$ and the sum in \eqref{eq:frac:LrGe} represents the interactions of node~$i$ with its neighbors. The interaction between two nodes $i$ and $j$ depends on the \textit{interaction function}~$g\ascP{x_{i}(t),x_{j}(t)}$ and on the adjacency matrix~$A$ of the graph, where the entry $a_{ij}=1$ indicates that nodes $i$ and $j$ are connected by a link (and $a_{ij}=0$ otherwise). The LrGe class comprises the mean-field approximation of SIS epidemics \cite{J52}, where $f_{i}\ascP{x_{i}(t)} =-\delta_{i}x_{i}(t)$ and $g\ascP{x_{i}(t),x_{j}(t)} =\beta_{ji}\ascP{1-x_{i}(t)} x_{j}(t)$. The local SIS rule is particularly simple: when node $j$ is infected, infect a healthy neighbor $i$ at a constant rate $\beta_{ji}$. The self-dynamics are likewise simple: when node $i$ is infected, recover at a constant rate $\delta_i$. The global emergence of most LrGe processes features phase transitions and other complex dynamics.

Although the Markovian description of an SIS epidemic is linear (and exactly solvable for small $N$, roughly limited to the RAM memory $2^{N_{\max}}$), the Markovian theory assumes that the sojourn time of a continuous-time process in a particular system state is an exponential random variable. In other words for a homogeneous SIS epidemic, the time to infect a healthy neighbor in the network as well as the time that an infected node cures are exponentially distributed with mean $\frac{1}{\beta}$ and $\frac{1}{\delta}$, respectively, where $\beta$ is the infection rate and $\delta$ is the curing rate of each node in the network. Real-world measurements (see e.g. \cite{J204}, \cite{J208}, \cite{J148}) of epidemics do not support exponential times. Unfortunately, extensions to non-Markovian settings are \textit{notoriously difficult}.

We focus on a particular type of Markovian extension, based on fractional calculus. The idea is simple: in the Markovian governing equation, the classical differential operator is replaced by a fractional differential operator of order $\alpha$, defined below in \eqref{eq:frac:Caputo_p0_m1}. The value $\alpha=1$ returns the Markovian process. As shown in Section \ref{ch:frac:sis}, the resulting ``fractional'' governing equation of any Markovian process is exactly solvable \cite{J175}, which is a major advantage. Usually, the physical phenomenon is understood, while the mathematical treatment is lagging behind. Here, on the other hand, we encounter an opposite situation where the mathematics is clear and complete, but its physical meaning is opaque \cite{J193}, which practically means that we cannot write an event-driven simulator, that encodes the interactions in the process and that converges towards the fractional Markov process if sufficiently many events are generated. In a different approach, Angstmann \textit{et al.} \cite{angstmann2021general} propose that the time spent by an individual in a given compartment (e.g. susceptible, infected, ...) is heavy-tailed. They then show that the mean-field equations of their process naturally include fractional derivatives. However, their resulting integral differential equations are not exactly solvable anymore, which lacks the major advantage of the fractional governing equation \eqref{eq:frac:FractionalMasterEquation} and its exact solution \eqref{eq:frac:solutionadimDE}, discussed in Sec.~\ref{ch:frac:sis:alpha_frac_stoch}.

This paper illustrates the challenge to unravel the fractional SIS continuous-time epidemic process on any graph. Surprising behavior emerges if the complicated and unknown dependence structure in the $\alpha$-fractional process is approximated by several kinds of independencies, as specified in Section~\ref{ch:frac:sim}. Given the huge conceptual advantage of the exact mathematical description as well as the solution of the $\alpha$-fractional extension of any Markov process, we consider the search towards its physical meaning as an important open research problem, which, we believe, is achievable. Our paper here may persuade the reader, while also demonstrating the challenge.

\section{The fractional SIS process}\label{ch:frac:sis}

\subsection{The Markovian SIS process on graphs}\label{ch:frac:sis:markov}
The contact graph $G$ consists of $N$ nodes, representing individuals, and $L$ links, representing contacts between individuals. The graph $G$ is described by the adjacency matrix $A$, where the element $a_{ij}=1$ if there is a link between node $i$ and node $j$, and $a_{ij}=0$ otherwise.\footnote{We assume simple graphs without self-loops, i.e. $a_{jj} = 0$ for any node $j$. The SIS process is readily extended to include self-infections, see e.g. \cite{J173}.} At any time $t$ in the continuous-time SIS process, each node is in one of two states: \textit{susceptible} or \textit{infectious}. In the Markovian SIS process, the curing time $\Tcure$ is exponentially distributed with rate $\delta$ and the infection time $\Tinf$ is exponentially distributed with rate $\beta$. At any given time, an infectious node $i$ cures at rate $\delta$, while an infectious node $i$ infects a susceptible neighbor $j$, i.e. $a_{ij}=1$, at a rate $\beta$.

The Markovian SIS process can be described as a continuous-time Markov chain with $2^{N}$ states \cite{J52,J173}. Each nodal state $X_{i}$ is a Bernoulli random variable, where $X_{i}=1$ means that node $i$ is infected, else ($X_{i}=0$) node $i$ is healthy. The ``system'' state of the ensemble of all nodes in the network is represented by the vector $(X_{1},X_{2},\ldots,X_{N})$. As explained in \cite{PA2}, we label the Markov state $m$ as $m=\sum_{i=1}^{N}x_{i}(m) 2^{i-1}$, where the binary $i$-th digit $x_{i}(m)$ represents the infectious state of a node $i$ in the network. In other words, any state $m$ in the Markov graph represents the infectious state of each node in the graph and since a nodal state $X_{i}$ is only 0 or 1, the combined \textit{binary} word $x_{N} \ldots x_{2}x_{1}$ equals $m$ in \textit{decimal} notation. In a graph with $N$ nodes, the total number of Markov states is $2^{N}$, all possible binary words with $N$ digits. The $2^{N}\times2^{N}$ infinitesimal generator $Q$, specified in \cite{J173}, has entries
\begin{align}\label{eq:frac:generator2N}
	q_{nm} =
	\begin{cases}
		-\delta & \text{if } n = m-2^{i-1};i=1,2,...,N \text{ and } x_{i}(m) = 1\\[3pt]
		- \beta\sum_{j=1}^{N} a_{ji} x_{j}(m) & \text{if } n = m+2^{i-1};i=1,2,...,N
		\text{ and } x_{i}(m) = 0\\[3pt]
		-\sum_{k=0;k\neq m}^{2^{N}-1} q_{km} & \text{if } n = m\\[3pt]
		0 & \text{otherwise}.
	\end{cases}
\end{align}

The time-dependence of the probability state vector $s(t)$ in SIS epidemics, with components
\begin{equation*}
	s_{m}(t) = \Prb{
		X_{1}(t)=x_{1}(m),
		X_{2}(t)=x_{2}(m),
		\ldots,
		X_{N}(t)=x_{N}(m)
	}
\end{equation*}
and normalization $\sum_{m=0}^{2^{N}-1}s_{m}(t)=1$, obeys the governing equation
\begin{equation}\label{eq:frac:MarkovianMasterEquation}
	\frac{\d}{\d t} s(t) = -Q s(t)
\end{equation}
with initial condition $s(0)$ and solution
\begin{equation}\label{eq:frac:MarkovianMasterEquationSolution}
	s(t) = \e^{-Qt} s(0)
\end{equation}
The $2^{N}\times1$ steady-state vector $s_{\infty}$ in which $\frac{\d}{\d t}s(t) = 0$ in \eqref{eq:frac:MarkovianMasterEquation} if $t\to\infty$, obeys $Qs_{\infty}=0$ implying that $s_{\infty}$ is the right-eigenvector belonging to the zero eigenvalue of $Q$, while the corresponding left-eigenvector is the all-one or unity vector $u=(1,1,\ldots, 1)$, that specifies the basic property $u^{\transpose}Q=0$ of any Laplacian $Q$ as demonstrated in \cite{GS2}. The steady-state vector $s_{\infty}$ of the SIS process corresponds to the all-healthy Markov state $0$, in which all nodal states are healthy.

\subsection{The \texorpdfstring{$\alpha$}{alpha}-fractional stochastic process}\label{ch:frac:sis:alpha_frac_stoch}

The $\alpha$-fractional extension of a continuous-time Markov process \eqref{eq:frac:MarkovianMasterEquation} is defined by the fractional governing equation\footnote{Time $t$ and infinitesimal generator $Q$ in the fractional governing equation are dimensionless (e.g. rescaled by the curing rate $\delta$: $t \to \delta t$, $Q \to Q/\delta$).} \cite{hilfer1995fractional,J175,J193},
\begin{equation}\label{eq:frac:FractionalMasterEquation}
	D_{0}^{\alpha}s_{\alpha}(t)=-Qs_{\alpha}(t)
\end{equation}
where the fractional order $\alpha\in(0,1]$. The Caputo fractional derivative is defined \cite{Gorenflo_2020,hilfer1995fractional}, \cite[Ch.~I]{MLG} as
\begin{equation}\label{eq:frac:Caputo_p0_m1}
	D_{0}^{\alpha}f(t)
	= \frac{1}{\Gamma(1-\alpha)}
	\int_{0}^{t}\frac{f^{\prime}(x)}{(t-x)^{\alpha}} \,\d x
	\quad\text{for }\alpha < 1
\end{equation}
which is a convolution integral of the classical derivative $f^{\prime}(t)$ of a function $f(t)$ with a (decreasing) power law $t^{-\alpha}$ in (time) $t$. In contrast to the classical derivative $f^{\prime}(t) =\lim\limits_{h\to 0}\frac{f(t+h)-f(t)}{h}$, which confines around the point $t$, the Caputo fractional derivative \eqref{eq:frac:Caputo_p0_m1} sums over all previous process states (from the beginning at $t=0$ on) weighted by a relatively slowly decaying ``power-law'' function $t^{-\alpha}$. Hence, the process at time $t$ depends on its entire past history, in a rather complicated way. The solution of the fractional governing equation \eqref{eq:frac:FractionalMasterEquation} with initial condition ${s_{\alpha}(0)}$ is \cite{hilfer1995fractional}
\begin{equation}\label{eq:frac:solutionadimDE}
	s_{\alpha}(t)=E_{\alpha}(-Qt^{\alpha})s_{\alpha}(0),
\end{equation}
where the Mittag-Leffler function \cite{Gorenflo_2020,MLG}
\begin{equation}\label{eq:frac:MittagLeffler}
	E_{a,b}(z)=\sum_{k=0}^{\infty}\frac{z^{k}}{\Gamma(b+ak)},
\end{equation}
converges for all complex numbers $z$ and $b$ if $\operatorname{Re}(a)>0$, implying that $E_{a,b}(z)$ is an entire function. In particular, the one-parameter version of the Mittag-Leffler function with $b=1$ is written as $E_{a,1}(z)=E_{a}(z)$ and $E_{1,1}(z)=\e^{z}$. In this work, all numerical evaluations of the Mittag-Leffler function are computed via the routine in \cite{GarrappaML2015}.

The fractional governing equation \eqref{eq:frac:FractionalMasterEquation} and its solution \eqref{eq:frac:solutionadimDE} only define the state probability $(s_{\alpha}(t))_{m}=\Prb{X_{\alpha}(t)=m}$, also called the \textit{marginal}, while the joint probabilities $\Prb{X_{\alpha}(t+u)=m,X_{\alpha}(t)=n}$ are not specified. If we define the transition matrix of the process as $P_{\alpha}(t)=E_{\alpha}(-Q t^{\alpha})$, then we observe that the semi-group property $P_{\alpha}(t+u)=P_{\alpha}(t)P_{\alpha}(u)$ of Markov processes is violated \cite{J193, hilfer1995fractional, J175}, which implies that the fractional governing equation \eqref{eq:frac:FractionalMasterEquation} can describe many different processes with the same marginals, but different joint probabilities. The steady-state distribution of any $\alpha$-fractional process in \eqref{eq:frac:FractionalMasterEquation}, obeying $\lim\limits_{t \to \infty}D_{0}^{\alpha}s_{\alpha}(t)=0$ such that $Qs_{\alpha}(\infty)=0$, corresponds to the Markov process generated by $Q$, as also shown in \cite{J193, hilfer1995fractional, J175}.

\section{Evaluation of surrogate physical processes}\label{ch:frac:sim}

We search for a physical process which can reproduce the $\alpha$-fractional SIS process. We consider the fractional SIS process on the complete graph of $N=9$ nodes with infection rate $\beta=0.5$, curing rate $\delta=1$, and fractional order $\alpha \in \{1, 0.9, 0.7, 0.5\}$. We compare the prevalence (average fraction of infected nodes) measured in simulations of each surrogate physical process with the exact solution of the fractional SIS process. Each simulation is initialized with one infectious node, while the remaining nodes are susceptible and we average over $10^4$ trials.

\subsection{The Mittag-Leffler SIS process}\label{ch:frac:sim:ml_sis}

\begin{figure}[H]
	\centering
	\includegraphics[width = 0.98\columnwidth]{\CWD/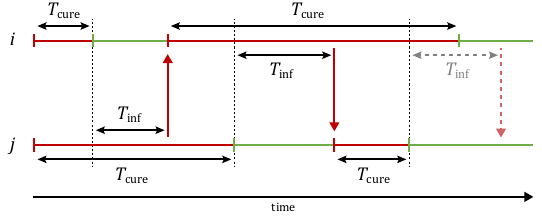}
	\caption{Timeline of an SIS process on two nodes. Green indicates that a node is susceptible and red indicates that a node is infectious. The curing time $\Tcure$ describes the time taken for an infectious node to recover while the infection time $\Tinf$ describes the time for an infectious node to infect a susceptible neighbor. The infection events are illustrated by red arrows. In this example, node $i$ and node $j$ are initially infectious. Node $i$ cures and is subsequently infected again by node $j$. Node $j$ then cures and is subsequently infected again by node $i$. Node $j$ then cures again. The final infection time exceeds the curing time of node $i$. Because node $i$ has already recovered, the infection does not happen and the SIS process ends.}
	\label{fig:frac:timeline_sis}
\end{figure}

Figure~\ref{fig:frac:timeline_sis} illustrates the timeline of an SIS process on two nodes and shows the role of the infection time $\Tinf$ and curing time $\Tcure$. In a Markovian SIS process, the infection time $\Tinf$ and curing time $\Tcure$ are exponentially distributed. Given the functional similarity between the $\alpha$-fractional \eqref{eq:frac:solutionadimDE} and the Markovian solution \eqref{eq:frac:MarkovianMasterEquationSolution}, we hypothesize that replacing the exponentially distributed infection and curing times with Mittag-Leffler distributed times may reproduce the physics of the fractional SIS process. We refer to the non-Markovian SIS process with Mittag-Leffler distributed infection time $T_{\text{inf}}$ and curing time $T_{\text{cure}}$ as the \textit{Mittag-Leffler SIS process}.

\begin{figure}[H]
	\centering
	\includegraphics[width = 0.8\columnwidth]{\CWD/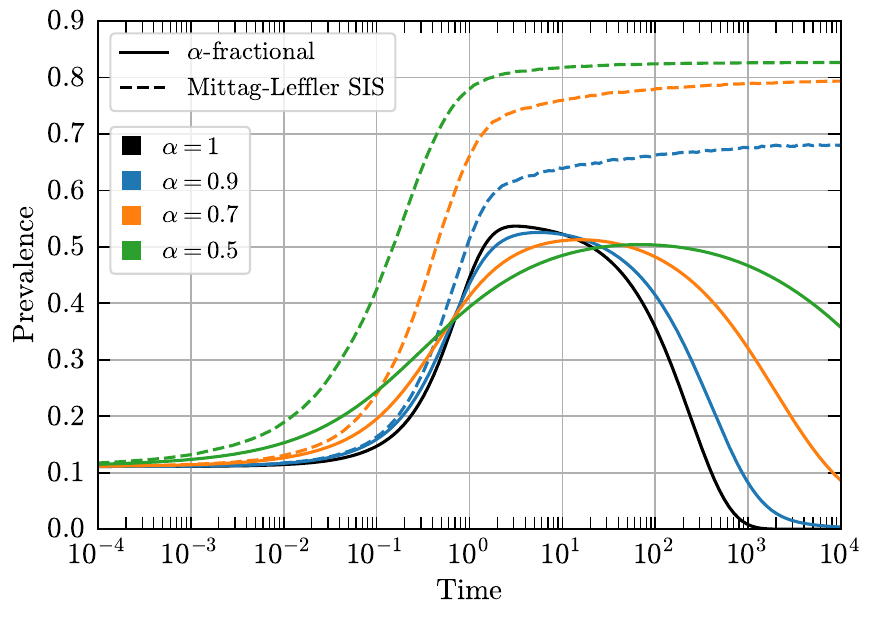}
	\caption{Average fraction of infectious nodes (prevalence) over time in the Mittag-Leffler SIS process (dotted lines) compared with the fractional process (solid lines). The infection time and curing time are Mittag-Leffler distributed with infection rate $\beta=0.5$, curing rate $\delta=1$, and shape parameter (fractional order) $\alpha\in\{0.9,0.7,0.5\}$. We consider the complete graph of $N=9$ nodes and each simulation is initialized with one infectious node while the remaining nodes are susceptible. For each shape parameter $\alpha$, we perform $10^{4}$ simulations and calculate the prevalence over time.}
	\label{fig:frac:SIS_ML_R1}
\end{figure}

The prevalence in Figure~\ref{fig:frac:SIS_ML_R1} of the Mittag-Leffler SIS process (dotted lines) compared with the exact solution of the $\alpha$-fractional SIS process (solid lines) shows \textit{drastically} different behavior. 
The prevalence of the Mittag-Leffler SIS process (dotted line in Figure~\ref{fig:frac:SIS_ML_R1})  increases for all times with a {\em decreasing} fractional order $\alpha$. The prevalence of the $\alpha$-fractional SIS process (solid lines in Figure~\ref{fig:frac:SIS_ML_R1}), on the other hand, decreases at times $10^{0}$ to $10^{1}$ with a {\em decreasing} fractional order $\alpha$ to revert again at large times. Thus, in the region where the prevalence is large, both processes behave oppositely in the fractional order $\alpha$. Finally, the $\alpha$-fractional SIS process decays to the all-healthy steady-state, whereas the Mittag-Leffler SIS process remains in the \textit{meta-stable} state where a macroscopic fraction of the network remains persistently infected.

In the $\alpha$-fractional SIS process the peak of the prevalence hardly changes with respect to the shape parameter $\alpha$, while the prevalence decays towards the physically correct steady state slower as $\alpha$ decreases. In the Mittag-Leffler SIS process instead, the system is above the epidemic threshold for any fractional order $\alpha$, due to the combined effects of the Mittag-Leffler distributed infection time and curing time. The Mittag-Leffler distribution has infinite mean for any $\alpha < 1$. The heavy-tailed curing time allows nodes to remain infectious for exceptionally long periods, contributing to the high prevalence observed in the Mittag-Leffler SIS process. Although the mean infection time is also infinite, the reason for the explosion in the prevalence is best understood by considering the Weibull distribution as an approximation of the Mittag-Leffler distribution (Appendix~\ref{app:frac:ml_wb}). At small times, the probability density function of the Mittag-Leffler distribution and Weibull distribution are very close (Appendix Figure~\ref{fig_app:frac:pdf_compare}, \cite[art. 101]{MLG}, Appendix Figure~\ref{fig_app:frac:isolate_infR1}). 
Weibull infection time is shown to lower the epidemic threshold and increase the prevalence as the shape parameter $\alpha$ decreases \cite{Boguna2014,J84}, explaining the increase in the prevalence of the Mittag-Leffler SIS process.

\subsection{The \texorpdfstring{$\alpha$}{alpha}-fractional semi-Markov process}\label{ch:frac:sim:semi}

\begin{figure}[H]
	\centering
	\includegraphics[width = 0.98\columnwidth]{\CWD/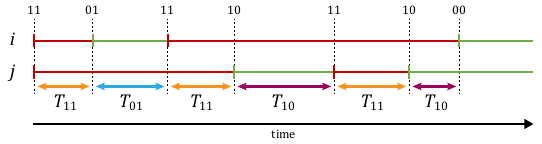}
	\caption{Timeline of a semi-Markov SIS process on two nodes. Green indicates that a node is susceptible and red indicates that a node is infectious. Each state $m$ in the semi-Markov process encodes the viral state of every node in the network, e.g. in state $01$, node $i$ is susceptible (0) and node $j$ is infectious (1). In a semi-Markov process, the state transitions are Markovian and the probability of transitioning from state $m$ to state $n$ is given by the entry $p_{nm}$ in the probability transition matrix $P$. However, the sojourn time $T_m$ in each state $m$ can take a general distribution (whereas in a Markovian process, the sojourn times are exponentially distributed).}
	\label{fig:frac:timeline_semi}
\end{figure}

Figure~\ref{fig:frac:timeline_semi} illustrates the timeline of a semi-Markov SIS process on two nodes. The semi-Markov SIS process describes the evolution of the system state (the joint state of all nodes) and not the underlying interactions between nodes. If the sojourn time in each system state is exponentially distributed, then the semi-Markov process reduces to a Markovian process.

\begin{figure}[H]
	\centering
	\includegraphics[width = 0.8\columnwidth]{\CWD/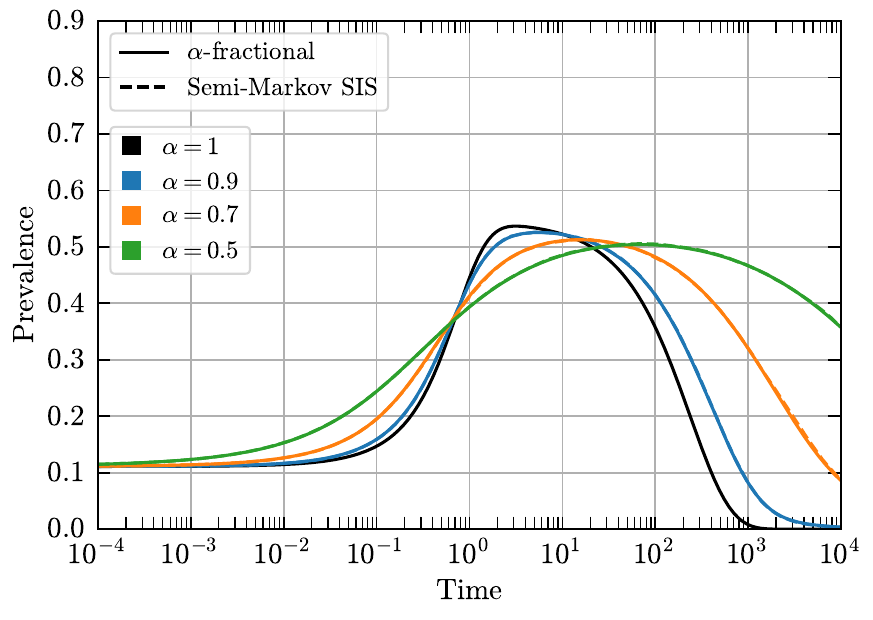}
	\caption{Average fraction of infected nodes (prevalence) over time in the semi-Markov SIS process (dotted lines) compared with the fractional process (solid lines). The sojourn time in each state $m$ is Mittag-Leffler distributed with rate $q_{mm}^{(1/\alpha)}$ where $\alpha$ is the shape parameter (fractional order) $\alpha\in\{0.9,0.7,0.5\}$ and $q_{mm}$ is the diagonal entry of the Markovian infinitesimal generator $Q$ corresponding to state $m$. We consider the complete graph of $N=9$ nodes and each simulation is initialized with one infectious node while the remaining nodes are susceptible. For each shape parameter $\alpha$, we perform $10^{4}$ simulations and calculate the prevalence over time.}
	\label{fig:frac:SIS_Semi}
\end{figure}

As explained in \cite{J193}, a semi-Markov SIS process with Mittag-Leffler distributed sojourn times satisfies the fractional state equation \eqref{eq:frac:FractionalMasterEquation}. Given the infinitesimal generator $Q$ of a Markov process, a corresponding $\alpha$-fractional semi-Markov process is characterized by the same embedded Markov chain $V$, with elements $V_{nm}=-q_{nm}/q_{mm}$, and Mittag-Leffler sojourn times $\Prb{T_m \leq t} = 1-E_{\alpha}(-q_{mm}t^{\alpha})$. Figure~\ref{fig:frac:SIS_Semi} shows a comparison of the prevalence in the semi-Markov SIS process (dotted lines) with the exact solution of the fractional SIS process (solid lines). The curves coincide exactly as expected.

The semi-Markov process can be viewed as an inversion of the ``Local rule, Global emergence'' paradigm. In the Markovian SIS process, the infection and curing processes of the nodes (Local rule) lead to an infinitesimal generator $Q$ which describes the evolution of the states of all of the nodes (Global emergence). In contrast, the semi-Markov process directly describes the evolution of the states of all of the nodes without characterizing the underlying infection and curing processes. As a result, the $\alpha$-fractional semi-Markov process does not add insight into the $\alpha$-fractional SIS process, even worse, it produces non-physical effects.

Indeed, each state $m$ of the $\alpha$-fractional semi-Markov SIS process is shown in \cite[Sec.~V.A]{J193} as decomposed into competing infection and curing processes and the fastest of these processes dictates the next transition. However, two major problems arise, which contradict physical observations: (I) all competing processes are not independent and (II) when a state transition occurs, all residual times of competing infection and curing processes are neglected, due to the semi-Markov ``restart'' property. Dependence in (I) implies that the curing process of some node $i$ directly influences the infection and curing processes of every other node in the network. Restart (II) implies that, if a state transition event occurs before node $i$ can cure, then the curing process of node $i$ is reset as if that curing of node $i$ so far has never happened. The beautiful memoryless property of the exponential and fundamental property in Markov processes allows a reset, because the remaining time to cure is the same as the time to cure after reset \cite[pp. 42-43, pp. 399-401]{PA2}. Both effects (I) and (II) are clearly nonphysical. 

In conclusion, simulating the $\alpha$-fractional semi-Markov SIS process is pointless, because the $\alpha$-fractional semi-Markov SIS process merely reproduces the same state probabilities as the $\alpha$-fractional stochastic process, thereby distorting the physics by effects (I) and (II).

\subsection{Time-varying SIS process}\label{ch:frac:sim:tv_sis}

Due to the striking difference in Section~\ref{ch:frac:sim:ml_sis} between the fractional SIS process and the Mittag-Leffler SIS process, we propose a different approach inspired by the ``marginal'' equivalent time-inhomogeneous process \cite[Sec.~4]{dalessandro2026revisiting}. As summarized in Appendix~\ref{app:frac:tv_frac}, a time-varying  matrix $Q(t; \alpha)$ in the ordinary linear differential equation
\begin{equation}
	\frac{\d}{\d t} s_\alpha(t) = -Q(t;\alpha) s_\alpha(t)
\end{equation}
\noindent produces the same solution as the $\alpha$-fractional governing equation \eqref{eq:frac:solutionadimDE}. The time-varying matrix $Q(t; \alpha)$ is unfortunately complicated and has time-dependent eigenvalues \eqref{eq_app:frac:operatorrule2} which are given by a ratio of Mittag-Leffler functions \cite[Theorem~4.1]{dalessandro2026revisiting}. Furthermore, the matrix $Q(t; \alpha)$ cannot be easily decomposed into independent infection and curing processes.

Therefore, we consider a simplification $\hat{Q}(t; \alpha)$ of the matrix $Q(t; \alpha)$, which replaces the Mittag-Leffler functions by simple asymptotics.  The simplification $\hat{Q}(t; \alpha)$ results in the infinitesimal generator of a Markovian SIS process with a time-varying infection rate $\beta(t;\alpha)$ and curing rate $\delta(t;\alpha)$, which have the form of a Weibull hazard function,
\begin{align}
	\beta(t;\alpha) & =\alpha\beta t^{\alpha-1}\label{eq:frac:inhom_rate_inf}\\
	\delta(t;\alpha) & =\alpha\delta t^{\alpha-1}.\label{eq:frac:inhom_rate_cure}
\end{align}
We refer to the Markovian SIS process with time-varying infection rate \eqref{eq:frac:inhom_rate_inf} and curing rate \eqref{eq:frac:inhom_rate_cure} as the ``\textit{time-varying SIS process}''. The physics of the time-varying SIS process are precisely the same as the Markovian SIS process but the infection rate and curing rate are now time-dependent. Therefore, our time-varying SIS process has a time-varying infinitesimal generator $\hat{Q}(t; \alpha)=\alpha t^{\alpha-1}Q$ where $Q$ is the Markovian infinitesimal generator with entries specified in \eqref{eq:frac:generator2N}.

We expect that our time-varying SIS process may reproduce the qualitative behavior of the fractional SIS process. Since the effective infection rate $\frac{\beta(t;\alpha)}{\delta(t;\alpha)}=\frac{\beta}{\delta}$ remains constant with respect to the time $t$ and the fractional order $\alpha$, the steady-state of our time-varying SIS process is the same as that of the Markovian SIS process, precisely as in the fractional SIS process. Initially the rates are extremely high while in the large-time limit they decay as a power-law. The rates decay faster as the fractional order $\alpha$ decreases. Furthermore, our simplified time-varying infinitesimal generator $\hat{Q}(t; \alpha)=\alpha t^{\alpha-1}Q$ corresponds the small-time limit $Q(t;\alpha) \simeq \frac{t^{\alpha-1}}{\Gamma(\alpha)}Q$ described in Appendix~\ref{app:frac:tv_frac} because $\frac{1}{\Gamma(\alpha)} \simeq \alpha$ for $\alpha\in(0,1]$. Hence, our simplified time-varying infinitesimal generator $\hat{Q}(t; \alpha)$ interpolates between the small-time regime and the steady-state of a stochastic process whose marginals satisfy the fractional governing equation \eqref{eq:frac:FractionalMasterEquation}.

\begin{figure}[H]
	\centering
	\includegraphics[width = 0.8\columnwidth]{\CWD/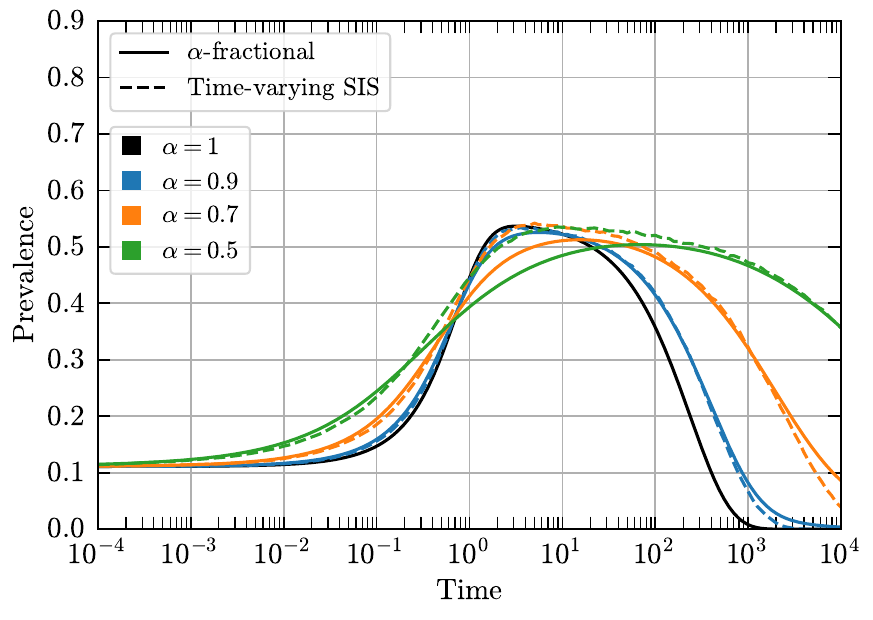}
	\caption{Average fraction of infected nodes (prevalence) over time in our time-varying SIS process (dotted lines) compared with the fractional process (solid lines). The time-varying infection rate $\beta(t;\alpha) = \alpha\beta t^{\alpha-1}$ and the time-varying curing rate $\delta(t;\alpha) =\alpha\delta t^{\alpha-1}$ where $\beta=0.5$, $\delta=1$, and $\alpha\in\{0.9,0.7,0.5\}$. We consider the complete graph of $N=9$ nodes and each simulation is initialized with one infectious node while the remaining nodes are susceptible. For each shape parameter $\alpha$, we perform $10^{4}$ simulations and calculate the prevalence over time.}
	\label{fig:frac:Yolo}
\end{figure}

The time-varying SIS process is simulated as described in Appendix~\ref{app:frac:tv_sis_sim}. Figure~\ref{fig:frac:Yolo} shows a comparison of our time-varying SIS process with the fractional SIS process \eqref{eq:frac:solutionadimDE}. Our time-varying SIS process reproduces the qualitative behavior of the fractional SIS process. At small times, our time-varying SIS process closely follows the fractional SIS process, but the fractional SIS process dies out slower. Indeed, the rates of our time-varying SIS process decay as $t^{\alpha-1}$ whereas the large-time limit \cite[Theorem 4.1.3]{dalessandro2026revisiting} of $Q(t; \alpha)$ decays as $t^{-1}$: the transition rates in the time-dependent generator $Q(t; \alpha)$ die out faster; hence slowing down the relaxation towards the steady state of the fractional process.

As the fractional order $\alpha$ decreases, the peak prevalence of the fractional SIS process decreases. In contrast, the peak prevalence of our time-varying SIS process does not change with respect to $\alpha$. This behavior is expected because as previously stated, the effective infection rate $\frac{\beta(t;\alpha)}{\delta(t;\alpha)}=\frac{\beta}{\delta}$ of our time-varying SIS process is constant with respect to time and is precisely the same as the Markovian effective infection rate.

\section{Conclusions}\label{ch:frac:conclusion}

The exact mathematical solution \eqref{eq:frac:solutionadimDE} for any $\alpha$-fractional Markov process \eqref{eq:frac:FractionalMasterEquation} is a strong driver to understand its underlying physics. Three surrogate processes, each of them with some strength, still incur discrepancies. Neither the Mittag-Leffler SIS process nor the $\alpha$-fractional semi-Markov process can facilitate a physical interpretation of the $\alpha$-fractional SIS process: the Mittag-Leffler SIS process is drastically different from the fractional SIS process, while the semi-Markov process violates observed physics of infections and curings.

The time-varying SIS process, on the other hand, reproduces much of the characteristic behavior of the $\alpha$-fractional SIS process. The physics are precisely the same as the Markovian SIS process: an infectious node recovers at rate $\delta(t; \alpha)$, while a susceptible node is infected by each of its infectious neighbors independently at rate $\beta(t; \alpha)$. The only difference with the Markovian SIS process is the time-dependent rates of the form of a Weibull hazard function (i.e. power-law decay as $t^{\alpha-1}$). In real epidemics, biological defense mechanisms start defeating viral penetration and cause epidemic rates to vary over time.

Despite the reasonably good approximation by the time-varying SIS process, the precise physical understanding of the $\alpha$-fractional SIS process remains on the research agenda, because the $\alpha$-fractional extension \eqref{eq:frac:FractionalMasterEquation} can be applied to \textit{any} Markov process.

\vspace{12pt}\noindent\textbf{Acknowledgment}

\noindent This research has been funded by the European Research Council (ERC) under the European Union's Horizon 2020 research and innovation programme (grant
agreement No 101019718).

{\footnotesize
	\bibliographystyle{unsrt}
	\bibliography{references.bib}
}

\clearpage
\appendix

\section{The Mittag-Leffler and Weibull distribution}\label{app:frac:ml_wb}
The Mittag-Leffler distribution with shape parameter $\alpha$ and rate $\lambda$ has distribution function $F_\mathrm{ML}(x)$ and density function $f_\mathrm{ML}(x)$ given by
\begin{align}
	F_\mathrm{ML}(x) &= 1 - E_{\alpha,1}(-(\lambda x)^\alpha)\\
	f_\mathrm{ML}(x) &= \lambda^{\alpha} x^{\alpha-1}E_{\alpha,\alpha}(-(\lambda x)^\alpha)
\end{align}

\noindent where $E_{\alpha,b}(z)$ is the Mittag-Leffler function
\begin{equation}
	E_{\alpha,b}(z) = \sum_{k=0}^{\infty} \frac{z^k}{\Gammaf{\alpha k + b}}.
\end{equation}

The Weibull distribution with shape parameter $\alpha$ and rate $\lambda$ has distribution function $F_\mathrm{WB}(x)$ and density function $f_\mathrm{WB}(x)$ given by
\begin{align}
	F_\mathrm{WB}(x) &= 1 - \expf{-(\lambda x)^\alpha}\label{eq_app:frac:wb_cdf}\\
	f_\mathrm{WB}(x) &= \alpha \lambda^\alpha x^{\alpha-1} \expf{-(\lambda x)^\alpha}
\end{align}

\begin{figure}[H]
	\centering
	\includegraphics[width = 0.8\columnwidth]{\CWD/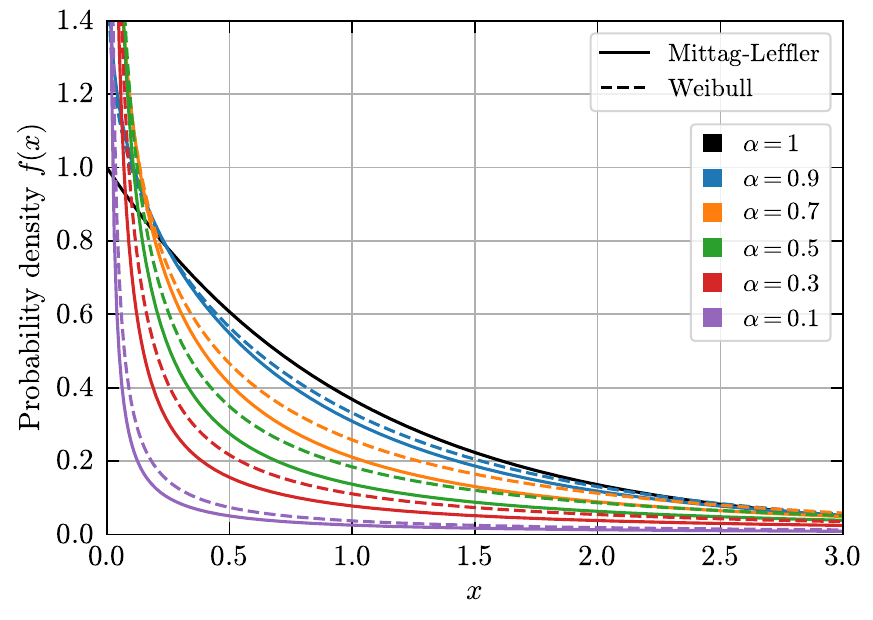}
	\caption{Comparison of Mittag-Leffler and Weibull probability density function for the same rate parameter $\lambda=1$.}
	\label{fig_app:frac:pdf_compare}
\end{figure}

For the same shape parameter $\alpha$ and rate $\lambda$, the Weibull distribution is quite close to the Mittag-Leffler distribution for small values \cite{MLG}. Figure~\ref{fig_app:frac:pdf_compare} compares the density function of the Mittag-Leffler and Weibull distribution for different shape parameters $\alpha$ with rate $\lambda=1$ and $x \in [0, 3]$. For shape parameter $\alpha=1$, both the Mittag-Leffler and Weibull distribution reduce to an exponential distribution with rate $\lambda$.

\begin{figure}[H]
	\centering
	\includegraphics[width = 0.8\columnwidth]{\CWD/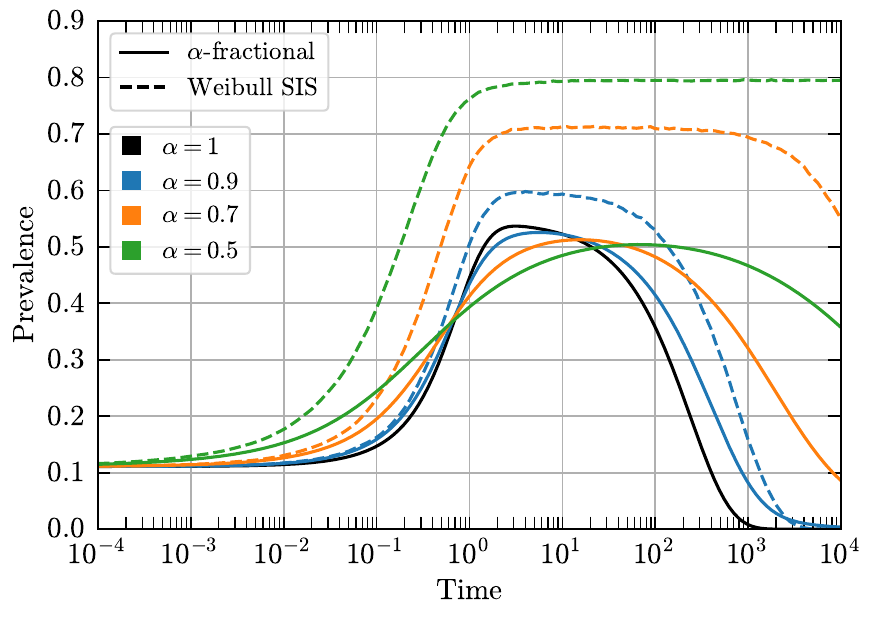}
	\caption{Average fraction of infected nodes (prevalence) over time in the Weibull SIS process (dotted lines) compared with the fractional process (solid lines). Averaged over $10^4$ trials.}
	\label{fig_app:frac:SIS_WB_R1}
\end{figure}

We consider the Weibull distribution as an approximation of the Mittag-Leffler distribution, and we similarly refer to the non-Markovian SIS process with Weibull distributed times as the \textit{Weibull SIS process}. Figure~\ref{fig_app:frac:SIS_WB_R1} shows the prevalence of the Weibull SIS process (dotted lines) compared with the exact solution of the fractional SIS process (solid lines). The Weibull SIS process shows similar qualitative behavior with the Mittag-Leffler SIS process. However, the behavior with respect to $\alpha$ is less extreme than the Mittag-Leffler SIS process.

\begin{figure}[H]
	\centering
	\subfloat[\label{fig_app:frac:isolate_infR1} Mittag-Leffler (solid lines) and Weibull (dotted lines) distributed infection time $\Tinf$. The curing time $\Tcure$ is exponential ($\alpha=1$).]{
		\includegraphics[width=0.47\textwidth]{\CWD/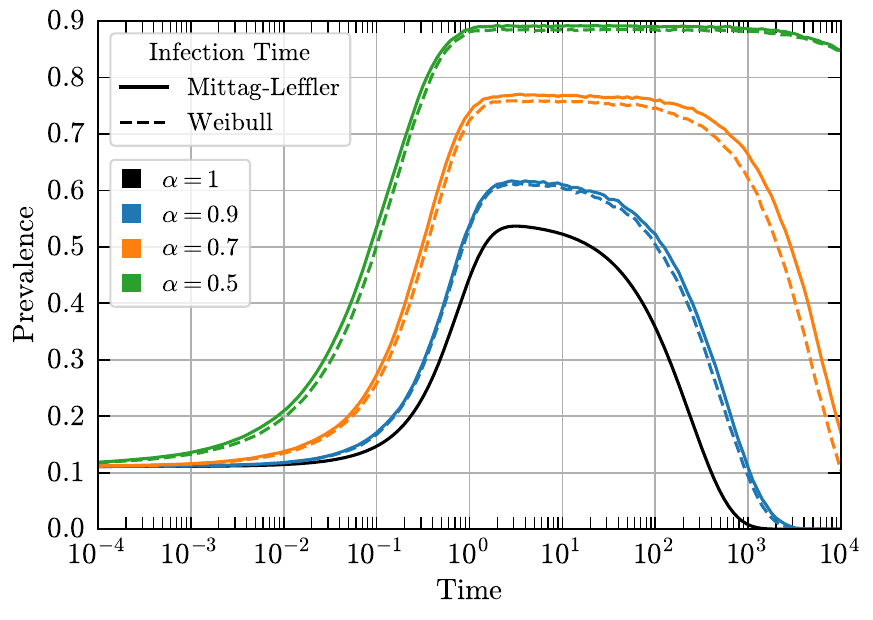}
	}
	\hfill
	\subfloat[\label{fig_app:frac:isolate_cure} Mittag-Leffler (solid lines) and Weibull (dotted lines) distributed curing time $\Tcure$. The infection time $\Tinf$ is exponential ($\alpha=1$).]{
		\includegraphics[width=0.47\textwidth]{\CWD/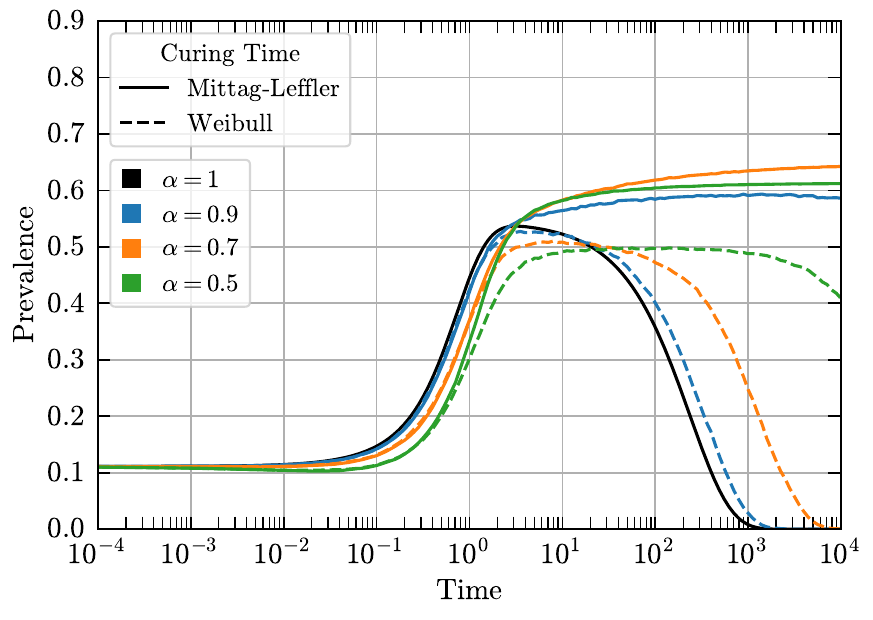}
	}
	\caption{Prevalence in SIS simulations where only the infection time $\Tinf$ or curing time $\Tcure$ is non-Markovian. The infection rate $\beta=0.5$ and the curing rate $\delta=1$. Averaged over $10^4$ trials.}
	\label{fig_app:frac:isolate}
\end{figure}

The explosion in the prevalence in the Mittag-Leffler and Weibull SIS process can be understood by considering non-Markovian infection time and curing time separately. Figure~\ref{fig_app:frac:isolate_infR1} shows the prevalence in the SIS process where the infection time $\Tinf$ is Mittag-Leffler (solid lines) or Weibull (dotted lines) distributed while the curing time $\Tcure$ is kept exponential ($\alpha=1$). Figure~\ref{fig_app:frac:isolate_cure} shows the prevalence in the SIS process where the curing time $\Tcure$ is Mittag-Leffler (solid lines) or Weibull (dotted lines) distributed while the infection time $\Tinf$ is kept exponential ($\alpha=1$). The remaining simulation parameters are the same as before. The infection rate $\beta=0.5$ and the curing rate $\delta=1$. For each shape parameter $\alpha$, we perform $10^4$ SIS simulations and measure the prevalence over time. Each simulation is initialized with one infectious node while the remaining nodes are susceptible.

As shown in Figure~\ref{fig_app:frac:isolate_infR1}, the SIS process with Mittag-Leffler infection time behaves very similarly compared to Weibull infection time. In both cases, the prevalence is much higher than Markovian infection time, which is consistent with the results of \cite{J84}. This behavior occurs because as the shape parameter $\alpha$ decreases, the Weibull and Mittag-Leffler distribution both become increasingly heavy-tailed. Although the probability density of very large times increases, the probability density of very small times also increases. The small-time behavior dominates because when a susceptible node $i$ has more than one infectious neighbor, the infectious neighbor with the shortest infection time is the one that succeeds in infecting node $i$. Since the Mittag-Leffler distribution and Weibull distribution are very similar at small times, we observe the same behavior between SIS with Mittag-Leffler and Weibull infection time.

On the other hand, Figure~\ref{fig_app:frac:isolate_cure} shows the SIS process with Mittag-Leffler curing time which is very different from Weibull curing time. The prevalence increases for Weibull curing time because the mean of the Weibull distribution increases as the shape parameter $\alpha$ decreases. Hence, nodes remain infected for longer, leading to an increase in the prevalence. For the Mittag-Leffler distribution, the mean diverges and the mean curing time is infinite, leading to a more drastic effect.

\section[Time-dependent equivalent of the alpha-fractional stochastic process]{Time-dependent equivalent of the $\alpha$-fractional stochastic process}\label{app:frac:tv_frac}

In \cite{mainardi2018note}, Mainardi shows that fractional relaxation equations can be equivalently represented by standard differential equations with time-dependent coefficients. In a similar vein, \cite{dalessandro2026revisiting} defines a continuous-time Markov process $\{ \hat{X}_{\alpha}(t), \ t \geq 0 \}$ whose marginals solve \eqref{eq:frac:FractionalMasterEquation} while also satisfying a master equation with time-dependent coefficient
\begin{equation}\label{eq_app:frac:TimeDepMarkov}
	\frac{\d}{\d t} s_{\alpha}(t) = - Q(t;\alpha) s_{\alpha}(t). 
\end{equation}
In particular, when $Q$ is a diagonalizable matrix with eigenvalue decomposition
\begin{equation}\label{eq_app:frac:decomp}
	Q = \sum_{k=1}^{2^N} \mu_{k} x_{k} y_{k}^{\transpose},
\end{equation}
where $\mu_{k}$ is the eigenvalue belonging to the right-eigenvector $x_{k}$ and the left-eigenvector $y_{k}$ of $Q$, the time-dependent matrix has to be defined as
\begin{equation}\label{eq_app:frac:TimeDepDecomp}
	Q(t;\alpha) = \sum_{k=1}^{2^N} \mu_k(t;\alpha) x_{k} y_{k}^{\transpose},
\end{equation}
with
\begin{equation}\label{eq_app:frac:operatorrule2}
	\mu_i(t;\alpha) =  t^{\alpha-1} \mu_{i}  \frac{  E_{\alpha,\alpha}(-\mu_{i} t^{\alpha})}{  E_{\alpha}(-\mu_{i} t^{\alpha})}.
\end{equation}

When $t$ tends to zero, expressing the ratio in the right-hand side of \eqref{eq_app:frac:operatorrule2} as the ratio between the Taylor series \eqref{eq:frac:MittagLeffler} of the Mittag-Leffler function with $x = \mu_{i} t^{\alpha}$, we obtain:
\begin{align*}
	\frac{  E_{\alpha,\alpha}(-x)}{  E_{\alpha}(-x)} &= \frac{ \sum_{k=0}^{\infty} \frac{(-x)^k}{\Gamma(\alpha(1+k))} }{\sum_{k=0}^{\infty} \frac{(-x)^k}{\Gamma(\alpha k+1)}} \simeq \frac{1}{\Gamma(\alpha)}.
\end{align*}
The time-dependent eigenvalues \eqref{eq_app:frac:operatorrule2} thus become, for small $t$, 
\begin{equation*}
	\mu_i(t;\alpha) \simeq  t^{\alpha-1} \frac{\mu_i}{\Gamma(\alpha)}.
\end{equation*}
It follows that the time-dependent matrix $Q(t;\alpha)$, for small $t$, is approximated by 
\begin{equation}\label{eq_app:frac:TimeDepMatrixLimit}
	Q(t;\alpha) \simeq \frac{t^{\alpha-1}}{\Gamma(\alpha)}Q,
\end{equation}
which means that the dynamics of the process at small enough times is governed by $Q$ with a power-law pre-factor. At large times, the process $\hat{X}_{\alpha}(t)$ will converge to the steady-state distribution of the Markov process generated by $Q$. The speed of convergence depends on the large-time limit of the Mittag-Leffler function $E_{\alpha}(-Qt^{\alpha})$, i.e. the power law decay $t^{-\alpha}$ \cite{MLG}.

To summarize, the process $\hat{X}_{\alpha}(t)$ defined in \cite{dalessandro2026revisiting}, presents the following properties:
\begin{enumerate}
	\item The vector of the marginals of the process, i.e. $(s_{\alpha}(t))_i = \Prb{\hat{X}_{\alpha}(t) = i}$, satisfies the fractional master equation \eqref{eq:frac:FractionalMasterEquation};
	\item The small-time behavior of the process can be approximated by a Markov process whose infinitesimal generator equals \eqref{eq_app:frac:TimeDepMatrixLimit};
	\item The steady state distribution of the process $\hat{X}_{\alpha}(t)$ corresponds to the one of the Markov process generated by $Q$.
\end{enumerate}

If the steady-state of $Q$ is not unique, the final state of the process will be a linear combination of the available steady states, weighted according to the initial condition distribution.

\section{Simulating the time-varying Markovian SIS process}\label{app:frac:tv_sis_sim}

A time-varying Markovian SIS process may be simulated using a standard discrete event simulator by defining a time-varying infection time $\Tinf(t)$ and curing time $\Tcure(t)$. Here, we demonstrate using the curing time $\Tcure(t)$ but the same holds for the infection time $\Tinf(t)$.

For a random variable $X$, the hazard function $h_X(t)=\frac{f_X(t)}{1-F_X(t)}$ describes the instantaneous event rate at time $t$ given that the event has not occurred yet, where $f_X(t)$ is the density function and $F_X(t)$ is the distribution function. Consider a time-varying Markovian SIS process where the time-varying curing rate $\delta(t)$ is given by
\begin{equation}\label{eq_app:frac:delta_weibull}
	\delta(t) = \alpha \delta t^{\alpha-1}
\end{equation}
\noindent which is the hazard function of a Weibull distributed \eqref{eq_app:frac:wb_cdf} random variable $X$ with rate $\lambda=\delta^{1/\alpha}$. For a node that becomes infected at time $t$, we define the time-varying curing time as the residual random variable $\Tcure(t) = (X-t) | (X > t)$. Hence, at any given time in the simulation, every node which has not cured yet will have an instantaneous curing rate given by \eqref{eq_app:frac:delta_weibull}.
\end{document}